# Principles of Heisenberg’s Matrix Mechanics

Masud Mansuripur[*]

James C. Wyant College of Optical Sciences, The University of Arizona, Tucson

**Abstract**. Werner Heisenberg’s landmark paper of July 1925 introduced matrix mechanics as a systematic approach to handling quantum effects. While the ‘old’ quantum theory — developed primarily through the works of Planck, Einstein, Bohr, and Sommerfeld during the first quarter of the twentieth century, with important later contributions from Bose and de Broglie — showed significant promise, it lacked a coherent theoretical framework. The present paper explores the conceptual underpinnings of Heisenberg’s original publication, along with the contributions of Max Born and Pascual Jordan, who shortly thereafter placed modern quantum mechanics on a firm mathematical footing.

**1. Introduction**. Werner Heisenberg’s July 1925 paper revolutionized our understanding of the physical world in general and quantum mechanics in particular.[1] In this groundbreaking work, Heisenberg proposed that an array of transition amplitudes between various stationary states of an atomic system, paired with their corresponding radiated frequencies, should replace the position variables $q(t)$ that had traditionally been used to describe the motion of the system. He argued that only experimentally observable quantities should appear in the fundamental theory. Heisenberg did not modify the equations of motion governing the position and momentum of the underlying particles — equations established by the Lagrange–Hamilton formulation of classical Newtonian mechanics. Instead, he used these equations to redefine the conjugate momenta $p(t)$ and relate them to his reinterpreted position variables. By doing so, Heisenberg revised the kinematics of classical mechanics while adhering to its general structural and dynamical rules.[2]

In the ‘old’ quantum theory of Planck, Einstein, Bohr, and Sommerfeld, quantization was achieved through *ad hoc* procedures for energy, angular momentum, or action, all involving the Planck constant $h$ (or the reduced Planck constant $\hbar = h/2\pi$). Heisenberg reinterpreted the old quantization rules, proposing an alternative framework that — within months of his paper’s publication — was shown to lead to the canonical commutation relation between $q$ and $p$.[3,4] Upon applying his theoretical framework to the harmonic oscillator, Heisenberg successfully confirmed both energy conservation and the Bohr frequency rule — namely, that the (angular) frequency of light emitted or absorbed in a transition equals the energy difference between the initial and final atomic states divided by $\hbar$.

We begin in Sec. 2 with a brief analysis of a classical harmonic oscillator in one-dimensional space, showing how quantization in accordance with the old quantum theory leads to discrete oscillation amplitudes and, consequently, discrete energy levels. A mathematical treatment of anharmonic oscillators is more difficult but, as shown in Sec. 3, approximate solutions to their equations of motion can be obtained via perturbative methods. Both harmonic and anharmonic oscillators in one-dimensional space were targets of Heisenberg’s original paper.[2] We describe Heisenberg’s notions of quantum state, transition amplitude, and transition frequency in Sec. 4. The September 1925 paper by Born and Jordan put Heisenberg’s formalism on a sound mathematical basis by organizing his array of transition amplitudes (as well as other dynamical variables) into matrices.[3] The Born–Jordan paper also translated Heisenberg’s quantization condition into the canonical commutation relation $[\tilde{q}, \tilde{p}] = \mathrm{i}\hbar\tilde{\mathbb{I}}$, as explained in Sec. 5. The non-commutativity of matrix multiplication requires certain specific rules for differentiating matrix products such as $\tilde{q}^r \tilde{p}^s$, where $\tilde{q}$ and $\tilde{p}$ are position and momentum matrices, while $r$ and $s$ are non-negative integers. These rules are described, and their consequences elaborated, in Sec. 6.

[*]email address: masud@optics.arizona.edu

In Sec. 7, we show how the canonical commutation relation, in conjunction with matrix multiplication and differentiation rules, yields the Hamiltonian equations of motion, not only for $\tilde{q}$ and $\tilde{p}$, but also more generally for dynamical variables $A(\tilde{q}, \tilde{p})$ that are expressible as linear combinations of terms such as $\tilde{q}^r \tilde{p}^s$. The culmination of this section is the Heisenberg equation of motion $\dot{A} = [A, H]/\mathrm{i}\hbar$, with the over-dot representing differentiation with respect to time. The equation of motion is subsequently solved for the (one-dimensional) harmonic oscillator in Sec. 8 to reveal the transition amplitudes (i.e., elements of the $\tilde{q}$ matrix), as well as the discrete energy levels and also the transition frequencies between adjacent energy eigenstates. Section 9 is devoted to an alternative derivation of the canonical commutation relation through the use of classical Poisson brackets, as originally proposed by Paul Dirac.[5] The paper closes with summary remarks in Sec. 10.

**2. Quantization of classical harmonic oscillator in accordance with old quantum theory**. The classical one-dimensional harmonic oscillator obeys Newton's law of motion $m\ddot{q}(t) = -\alpha q(t)$. Here, $m$ is the mass of a point particle, $q(t)$ is the particle's position at time $t$ along its direction of motion, and $\alpha$ is a positive force constant — the corresponding potential energy being $\phi(q) = ½\alpha q^2$. The solution of the above equation is $q(t) = A \cos(\omega t + \varphi)$, with $\omega = (\alpha/m)^{½}$, where the amplitude $A$ and phase $\varphi$ are arbitrary. The quantization condition of the old quantum theory, namely, $\oint p \mathrm{d}q = nh$, with the integral taken over a single oscillation period, when applied to the harmonic oscillator yields

$$\int_{t=0}^{\tau} p\dot{q} \mathrm{d}t = \int_{t=0}^{2\pi/\omega} m\dot{q}^2 \mathrm{d}t = \int_{t=0}^{2\pi/\omega} mA^2\omega^2 \sin^2(\omega t + \varphi) \, \mathrm{d}t = ½mA^2\omega^2(2\pi/\omega)$$

$$= \pi m A^2 \omega = nh \qquad \rightarrow \qquad A_n = \sqrt{2n\hbar/m\omega}. \tag{1}$$

Thus, quantization results in a discrete sequence of increasing oscillation amplitudes $A_n$, but does not result in any new frequencies. The harmonic oscillator's discretized energy levels are

$$E_n = p^2/(2m) + ½\alpha q^2 = [mA_n\omega \sin(\omega t + \varphi)]^2/(2m) + ½\alpha A_n^2 \cos^2(\omega t + \varphi)$$

$$= ½m\omega^2 A_n^2 = n\hbar\omega. \tag{2}$$

The energy levels are seen to be integer-multiples of $\hbar\omega$, corresponding to the fundamental oscillation frequency $\omega$ and stemming directly from the discrete oscillation amplitudes $A_n$ given by Eq. (1). Note that this old quantum theory assigns $n = 0$ to the ground state with zero energy — a result that, in hindsight, is physically problematic, as it is inconsistent with the Uncertainty Principle later derived from matrix mechanics. In contrast, matrix mechanics yields $E_n = (n + ½)\hbar\omega$, as shown in Sec. 8. The non-vanishing ground-state energy $½\hbar\omega$ is a direct consequence of the canonical commutation relation $[q, p] = \mathrm{i}\hbar$; it reflects the impossibility of simultaneously reducing the position and momentum uncertainties to zero.

**3. Anharmonic oscillators**. The equation of motion for a one-dimensional anharmonic oscillator with a cubic perturbation is

$$\ddot{q}(t) + \omega_0^2 q(t) + \lambda q^2(t) = 0. \quad \leftarrow \boxed{\phi(q) = ½m\omega_0^2 q^2 + ⅓m\lambda q^3} \tag{3}$$

For sufficiently small oscillation amplitudes (or, equivalently, for small values of $\lambda$), the motion remains confined within the local potential well near $q = 0$ and is periodic. (**Note**: The local maximum $\phi_{\text{max}} = m\omega_0^6/6\lambda^2$ of the potential function $\phi(q)$ occurs at $q = -\omega_0^2/\lambda$. Periodic bounded motion about the origin exists only when the oscillator’s total energy is less than $\phi_{\text{max}}$.) Assuming a periodic motion with the fundamental frequency $\omega$, we write

$$q(t) = \sum_{n=-\infty}^{\infty} a_n e^{\text{i}n\omega t}. \tag{4}$$

Considering that $q(t)$ is real-valued, we must have $a_{-n} = a_n^*$. Substitution into the equation of motion yields

$$-\sum_{n=-\infty}^{\infty} n^2\omega^2 a_n e^{\text{i}n\omega t} + \omega_0^2 \sum_{n=-\infty}^{\infty} a_n e^{\text{i}n\omega t} + \lambda \sum_{n=-\infty}^{\infty} \sum_{m=-\infty}^{\infty} a_n a_m e^{\text{i}(n+m)\omega t} = 0. \tag{5}$$

Upon further simplifications, we arrive at

$$\sum_{n=-\infty}^{\infty} [(\omega_0^2 - n^2\omega^2)a_n + \lambda \sum_{k=-\infty}^{\infty} a_k a_{n-k}] e^{\text{i}n\omega t} = 0. \tag{6}$$

The coefficients of $e^{\text{i}n\omega t}$ for all values of $n$ must now be set to zero, yielding

$$\omega_0^2 a_0 + \lambda \sum_{k=-\infty}^{\infty} |a_k|^2 = 0, \tag{7}$$

$$(\omega_0^2 - n^2\omega^2)a_n + \lambda \sum_{k=-\infty}^{\infty} a_k a_{n-k} = 0; \qquad (n \neq 0). \tag{8}$$

As a simplified example, let us substitute $q(t) = a_0 + a_1 e^{\text{i}\omega t} + a_1^* e^{-\text{i}\omega t} + a_2 e^{\text{i}2\omega t} + a_2^* e^{-\text{i}2\omega t}$ into the equation of motion, Eq.(3), and proceed to ignore the $3^{\text{rd}}$ and $4^{\text{th}}$ harmonics to arrive at

$$\begin{aligned}
&\omega_0^2 a_0 + \lambda(a_0^2 + 2a_1 a_1^* + 2a_2 a_2^*) \\
&\quad + [(\omega_0^2 - \omega^2)a_1 + 2\lambda(a_0 a_1 + a_1^* a_2)]e^{\text{i}\omega t} + [(\omega_0^2 - \omega^2)a_1^* + 2\lambda(a_0 a_1^* + a_1 a_2^*)]e^{-\text{i}\omega t} \\
&\quad + [(\omega_0^2 - 4\omega^2)a_2 + \lambda(a_1^2 + 2a_0 a_2)]e^{\text{i}2\omega t} + [(\omega_0^2 - 4\omega^2)a_2^* + \lambda(a_1^{*2} + 2a_0 a_2^*)]e^{-\text{i}2\omega t} = 0.
\end{aligned} \tag{9}$$

The coefficients of the $1^{\text{st}}$, $2^{\text{nd}}$, and $4^{\text{th}}$ terms on the left-hand side of Eq.(9) are now set to zero — the $3^{\text{rd}}$ and $5^{\text{th}}$ terms automatically vanish, as they are complex conjugates of the $2^{\text{nd}}$ and $4^{\text{th}}$ terms. We obtain

$$\omega_0^2 a_0 + \lambda(a_0^2 + 2|a_1|^2 + 2|a_2|^2) = 0, \tag{10}$$

$$(\omega_0^2 - \omega^2)a_1 + 2\lambda(a_0 a_1 + a_1^* a_2) = 0, \tag{11}$$

$$(\omega_0^2 - 4\omega^2)a_2 + \lambda(a_1^2 + 2a_0 a_2) = 0. \tag{12}$$

Dividing Eq.(11) by $a_1$, and Eq.(12) by $a_2$, and writing $a_1 = |a_1|e^{\text{i}\varphi_1}$, and $a_2 = |a_2|e^{\text{i}\varphi_2}$ reduces these equations to

$$(\omega_0^2 - \omega^2) + 2\lambda a_0 + 2\lambda|a_2|e^{\text{i}(\varphi_2 - 2\varphi_1)} = 0, \tag{13}$$

$$(\omega_0^2 - 4\omega^2) + (\lambda|a_1|^2/|a_2|)e^{-\text{i}(\varphi_2 - 2\varphi_1)} + 2\lambda a_0 = 0. \tag{14}$$

Considering that $\omega_0, \omega, a_0$, and $\lambda$ are all real-valued, Eqs.(13) and (14) require $e^{\text{i}(\varphi_2 - 2\varphi_1)}$ to be real as well, restricting its values to $\pm 1$. In either case, we end up with three equations in four unknowns, which can be solved by picking an arbitrary value for $\omega$, then solving for $a_0$, $|a_1|$, and $|a_2|$. This shows that — within the truncated Fourier representation adopted here — a continuum of periodic solutions exists for the anharmonic oscillator, parametrized by the oscillation frequency $\omega$. The energy of the oscillator, $E = p^2/(2m) + \phi(q)$, turns out to be time-independent since the oscillator is undamped and unforced. For energies below the escape threshold (i.e., below the local maximum of the potential), the oscillator executes periodic bounded motion. The Bohr-Sommerfeld quantization condition $\oint p\mathrm{d}q = nh$ can then be invoked to quantize the energy in accordance with the old quantum theory. This restricts the frequency $\omega$ and the oscillation amplitude to discrete values that continue to satisfy the equation of motion. In principle, the equation of motion must be solved to sufficient accuracy to obtain reliable values of $\omega$, the harmonic amplitudes, and quantized values of the energy $E$.

In general, one can use perturbative methods to find approximate solutions of the equation of motion. For instance, in second-order perturbation in powers of the (small) coefficient $\lambda$ of anharmonicity, one writes the amplitudes as $a_n = a_n^{(0)} + \lambda a_n^{(1)} + \lambda^2 a_n^{(2)}$ and the squared oscillation frequency as $\omega^2 = \omega_0^2 + \lambda\omega_1^2 + \lambda^2\omega_2^2$. Additionally, this requires the recognition that only the first few amplitudes $a_n$ need be considered for the perturbative method up to a given order. The Fourier expansion method becomes increasingly unwieldy for higher-order perturbations or more complex anharmonic potentials, motivating the use of alternative techniques.

An alternative approach to solving the equation of motion is provided by the time-domain perturbative method of Poincaré and Lindstedt. The following example shows the efficacy of this method in the specific case of the quartic potential function $\phi(q) = \tfrac{1}{2}m\omega_0^2 q^2 + \tfrac{1}{4}m\lambda q^4$, with $\lambda > 0$ (the so-called free Duffing oscillator). Define $\tau = \omega t$ and write the equation of motion as

$$\omega^2\ddot{q}(\tau) + \omega_0^2 q(\tau) + \lambda q^3(\tau) = 0. \tag{15}$$

Proceed by expanding the sought-after solutions for $q(\tau)$ and $\omega^2$ as power series in $\lambda$ (up to the desired order of approximation). For first-order perturbative solutions, the assumed expansions are

$$q(\tau) = q_0(\tau) + \lambda q_1(\tau) + \mathcal{O}(\lambda^2), \tag{16}$$

$$\omega^2 = \omega_0^2 + \lambda\omega_1^2 + \mathcal{O}(\lambda^2). \tag{17}$$

Substitute the above expressions into the equation of motion, and retain only the zeroth- and first-order terms in $\lambda$, namely,

$$\begin{aligned}
&[\omega_0^2 + \lambda\omega_1^2 + \mathcal{O}(\lambda^2)][\ddot{q}_0(\tau) + \lambda\ddot{q}_1(\tau) + \mathcal{O}(\lambda^2)] + \omega_0^2[q_0(\tau) + \lambda q_1(\tau) + \mathcal{O}(\lambda^2)] \\
&\qquad + \lambda[q_0^3(\tau) + 3\lambda q_0^2(\tau)q_1(\tau) + 3\lambda^2 q_0(\tau)q_1^2(\tau) + \lambda^3 q_1^3(\tau) + \mathcal{O}(\lambda^2)] = 0.
\end{aligned} \tag{18}$$

The zeroth-order term now yields

$$\omega_0^2\ddot{q}_0(\tau) + \omega_0^2 q_0(\tau) = 0 \quad \rightarrow \quad q_0(\tau) = A\cos(\tau). \tag{19}$$

Equating the first-order term to zero, we find

$$\begin{aligned}
&\lambda\omega_0^2\ddot{q}_1(\tau) + \lambda\omega_1^2\ddot{q}_0(\tau) + \lambda\omega_0^2 q_1(\tau) + \lambda q_0^3(\tau) = 0 \\
\rightarrow\ &\omega_0^2[\ddot{q}_1(\tau) + q_1(\tau)] = A\omega_1^2\cos(\tau) - A^3\cos^3(\tau) = A\omega_1^2\cos(\tau) - \tfrac{1}{4}A^3[\cos(3\tau) + 3\cos(\tau)] \\
&\qquad = A(\omega_1^2 - \tfrac{3}{4}A^2)\cos(\tau) - \tfrac{1}{4}A^3\cos(3\tau).
\end{aligned} \tag{20}$$

The term $\cos(\tau)$ on the right-hand side of Eq.(20) is a resonant excitation term for $q_1(\tau)$, which would lead to solutions of the form $\tau\sin(\tau)$ and $\tau\cos(\tau)$. Such solutions grow indefinitely with the time $t$ and are, therefore, unacceptable. By setting the coefficient $(\omega_1^2 - \tfrac{3}{4}A^2)$ of $\cos(\tau)$ to zero, we ensure the elimination of such unbounded solutions. In essence, setting $\omega_1^2 = \tfrac{3}{4}A^2$ shifts the resonance frequency away from $\omega_0$ to avoid divergent solutions. The remaining term in Eq.(20) now yields $q_1(\tau) = (A^3/32\omega_0^2)\cos(3\tau)$. The complete solution (up to the first order in $\lambda$) is thus

$$q(t) = A\cos(\omega t) + (\lambda A^3/32\omega_0^2)\cos(3\omega t), \qquad \omega^2 = \omega_0^2 + \tfrac{3}{4}\lambda A^2. \tag{21}$$

Note that the fundamental amplitude $A$ remains a free parameter, but the oscillation frequency $\omega$ and the amplitude of the third harmonic are both determined by $A$. Quantization in accordance with the old quantum theory may now proceed by requiring that the action integral over a single oscillation period equal an integer-multiple of $h$; that is,

$$\int_{t=0}^{2\pi/\omega} p(t)\dot{q}(t)\mathrm{d}t = \mathcal{m}\int_{t=0}^{2\pi/\omega} [A\omega\sin(\omega t) + (3\lambda A^3\omega/32\omega_0^2)\sin(3\omega t)]^2\mathrm{d}t$$

$$\boxed{\text{neglecting terms of order } \lambda^2 \text{ and higher}} \rightarrow \; \cong \pi \mathcal{m} A^2\omega \cong \pi \mathcal{m} A^2\sqrt{\omega_0^2 + \tfrac{3}{4}\lambda A^2} = nh. \tag{22}$$

Solving the above equation for $A^2$ corresponding to the $n^{\text{th}}$ energy level in first-order perturbation, we find

$$\boxed{\hbar = h/2\pi}$$

$$(3\lambda/8\omega_0)A_n^4 + \omega_0 A_n^2 - 2n\hbar/\mathcal{m} \cong 0 \quad \rightarrow \quad A_n^2 \cong (2n\hbar/\mathcal{m}\omega_0) - \lambda(3n^2\hbar^2/2\mathcal{m}^2\omega_0^4). \tag{23}$$

The energy of the $n^{\text{th}}$ excited state can be computed from Eqs.(21) and (23), either as the maximum kinetic energy $E_n = \tfrac{1}{2}\mathcal{m}\dot{q}^2$ at $\omega t = \pi/2$, or as the maximum potential energy $E_n = \tfrac{1}{2}\mathcal{m}\omega_0^2 q^2 + \tfrac{1}{4}\mathcal{m}\lambda q^4$ at $\omega t = \pi$. Either way, the quantized energies (up to the first order in $\lambda$) are

$$E_n \cong n\hbar\omega_0 + \lambda\left(\frac{3n^2\hbar^2}{8\mathcal{m}\omega_0^2}\right). \tag{24}$$

In contrast to the energy levels of the harmonic oscillator given by Eq.(2), those of the Duffing oscillator in Eq.(24) are *not* equally spaced.

**4. Heisenberg’s matrix mechanics**. The perturbative methods described in the preceding section, while effective for obtaining approximate solutions, illustrate a fundamental limitation of the old quantum theory: quantization is imposed *after* solving the classical equations of motion, rather than being built into the dynamical framework from the outset. Heisenberg’s revolutionary insight was to reformulate the essential kinematics so that quantization becomes an intrinsic feature of the theory.

Let an electron of mass $\mathcal{m}$ and electric charge $-e$ reside in a one-dimensional potential field $\phi(q)$. The quantized energy levels of the electron, starting from the lowest energy (ground) state, are $E_0, E_1, E_2, \cdots E_n, \cdots$. Upon absorbing a photon of energy $E_m - E_n = \hbar\omega_{mn}$, the electron undergoes a transition from an initial state $n$ to the higher-energy state $m$. Similarly, a transition from an initial state $n$ to the lower-energy state $m$ is accompanied by the release of a photon of energy $E_n - E_m = \hbar\omega_{nm}$. Heisenberg defined the transition frequency from state $n$ to state $m$ as $\omega_{m,n}$, abandoning the classical orbital frequencies that characterized periodic motion in favor of quantities determined solely by energy differences between states — the only experimentally accessible quantities. He instead invoked the Ritz combination principle of spectroscopy, namely, $\omega_{m,k} + \omega_{k,n} = \omega_{m,n}$, to ensure that the transition frequencies of his theory comply with the observed spectra. Heisenberg did use the actual energies $E_n$ of the various states of the electron in his description of the Hamiltonian, and ended up demonstrating (by the end of his paper) that, indeed, $\omega_{m,n} = (E_m - E_n)/\hbar$.

**Note**: $\omega_{m,n} \gtreqqless 0$ when $E_m \gtreqqless E_n$

In Heisenberg’s matrix mechanics, the “position” of the electron in its one-dimensional space $q$ is represented by the following matrix:

$$\tilde{q} = \begin{pmatrix} q_{0,0} & q_{0,1}e^{\mathrm{i}\omega_{0,1}t} & q_{0,2}e^{\mathrm{i}\omega_{0,2}t} & \cdots \\ q_{1,0}e^{\mathrm{i}\omega_{1,0}t} & q_{1,1} & q_{1,2}e^{\mathrm{i}\omega_{1,2}t} & \cdots \\ q_{2,0}e^{\mathrm{i}\omega_{2,0}t} & q_{2,1}e^{\mathrm{i}\omega_{2,1}t} & q_{2,2} & \cdots \\ \vdots & \vdots & \vdots & \ddots \end{pmatrix}. \tag{25}$$

The position matrix $\tilde{q}$ is square, semi-infinite, and Hermitian. The matrix element in row $m$ and column $n$ is $q_{m,n}e^{\mathrm{i}\omega_{m,n}}$, with integer indices $m$ and $n$ ranging from zero to infinity. The real-valued diagonal elements $q_{n,n}$ represent the time-independent part of the position variable associated with the electron in state $n$. (For potentials symmetric about the origin, these diagonal elements vanish identically.) The complex-valued off-diagonal elements $q_{m,n}e^{\mathrm{i}\omega_{m,n}t}$ represent the ‘transition amplitudes’ from state $n$ to state $m$. The assumed Hermiticity of the matrix implies that $q_{n,m} = q_{m,n}^*$. The structure of the squared matrix $\tilde{q}^2$ is similar to that of $\tilde{q}$, with the $(m, n)^{\mathrm{th}}$ element of $\tilde{q}^2$ being

$$q_{m,n}^{(2)} = \sum_{k=0}^{\infty} q_{m,k}e^{\mathrm{i}\omega_{m,k}t}q_{k,n}e^{\mathrm{i}\omega_{k,n}t} = \left(\sum_{k=0}^{\infty} q_{m,k}q_{k,n}\right)e^{\mathrm{i}\omega_{m,n}t}. \tag{26}$$

Note that the diagonal elements of $\tilde{q}^2$, namely, $q_{n,n}^{(2)} = \sum_{k=0}^{\infty}|q_{k,n}|^2$, are real-valued. Also, each off-diagonal element has the same time-dependence factor as that of the corresponding element of $\tilde{q}$ and, moreover, the matrix $\tilde{q}^2$ is Hermitian, since $\sum_{k=0}^{\infty} q_{n,k}q_{k,m} = (\sum_{k=0}^{\infty} q_{m,k}q_{k,n})^*$.

According to Eq.(26), a two-step transition from state $n$ to state $m$ involves a transition from $n$ to $k$, followed by a transition from $k$ to $m$, the amplitude of this transition being $q_{m,k}q_{k,n}$. In principle, all such transitions can occur, and since there is no way to tell which intermediate state $k$ has been involved in the transition, all these two-step $n \rightarrow m$ transition amplitudes must be added together — again, in accordance with Eq.(26).

The classical Hamiltonian of the electron under consideration is $H(q, p) = (p^2/2\mathcal{m}) + \phi(q)$. Consequently, the equations of motion derived from this Hamiltonian are

$$\dot{q} = \partial H/\partial p = p/\mathcal{m}, \tag{27a}$$

$$\dot{p} = -\partial H/\partial q = -\mathrm{d}\phi(q)/\mathrm{d}q. \tag{27b}$$

Heisenberg accepted the classical Hamiltonian along with the above equations of motion, with the caveat that the particle’s position $q$ and canonical momentum $p$ be replaced, respectively, by the matrix $\tilde{q}$ of Eq.(25) and by $\tilde{p} = \mathcal{m}\mathrm{d}\tilde{q}/\mathrm{d}t$. The momentum matrix of the electron thus becomes

$$\tilde{p} = \begin{pmatrix} 0 & \mathrm{i}\mathcal{m}q_{0,1}\omega_{0,1}e^{\mathrm{i}\omega_{0,1}t} & \mathrm{i}\mathcal{m}q_{0,2}\omega_{0,2}e^{\mathrm{i}\omega_{0,2}t} & \cdots \\ \mathrm{i}\mathcal{m}q_{1,0}\omega_{1,0}e^{\mathrm{i}\omega_{1,0}t} & 0 & \mathrm{i}\mathcal{m}q_{1,2}\omega_{1,2}e^{\mathrm{i}\omega_{1,2}t} & \cdots \\ \mathrm{i}\mathcal{m}q_{2,0}\omega_{2,0}e^{\mathrm{i}\omega_{2,0}t} & \mathrm{i}\mathcal{m}q_{2,1}\omega_{2,1}e^{\mathrm{i}\omega_{2,1}t} & 0 & \cdots \\ \vdots & \vdots & \vdots & \ddots \end{pmatrix}. \tag{28}$$

The commutation relation $[\tilde{q}, \tilde{p}] = \tilde{q}\tilde{p} - \tilde{p}\tilde{q} = \mathrm{i}\hbar\tilde{\mathbb{I}}$ was postulated for the matrices $\tilde{q}$ and $\tilde{p}$. (The motivation for this postulate is presented in the next section.) Note that the trace of $\tilde{q}\tilde{p}$ would equal that of $\tilde{p}\tilde{q}$ if the matrices were finite-dimensional, in which case the canonical commutation relation $[\tilde{q}, \tilde{p}] = \mathrm{i}\hbar\tilde{\mathbb{I}}$ could not possibly hold. The initial assumption that the matrix $\tilde{q}$ of Eq.(25) must be semi-infinite is, therefore, of fundamental importance.

**5. The heuristic argument leading to the canonical commutation relation.** We present the historical motivation for the postulated identity $[\tilde{q}, \tilde{p}] = \mathrm{i}\hbar\tilde{\mathbb{I}}$, which must ultimately be accepted as an axiom whose validity is confirmed by experimental agreement.

Consider a particle on a periodic trajectory along the $q$-axis, having fundamental angular frequency $\omega_n$ corresponding to an oscillation period $\tau_n = 2\pi/\omega_n$. The classical position $q(t)$ and momentum $p(t) = m\dot{q}(t)$ of the particle are given by the following Fourier series expansions:

$$q(t) = \sum_{k=-\infty}^{\infty} q_{n,k} e^{\mathrm{i}k\omega_n t}, \tag{29}$$

$$p(t) = \sum_{k=-\infty}^{\infty} p_{n,k} e^{\mathrm{i}k\omega_n t}. \tag{30}$$

$q_{n,k}$ and $p_{n,k}$ are standard Fourier amplitudes at this point; they are mapped to Heisenberg’s matrix elements further below.

The classical action $\mathcal{S}$ for this particle — oscillating as it does with the fundamental frequency $\omega_n$ in one-dimensional space along the $q$-axis — is readily found to be

$$\begin{aligned} \mathcal{S} = \oint p\mathrm{d}q &= \int_{t=0}^{\tau_n} p\dot{q}\mathrm{d}t = \sum_{k=-\infty}^{\infty} \sum_{k'=-\infty}^{\infty} (p_{n,k})(\mathrm{i}k'\omega_n q_{n,k'}) \int_{t=0}^{2\pi/\omega_n} e^{\mathrm{i}(k+k')\omega_n t} \mathrm{d}t \\ &= -\mathrm{i}2\pi \sum_{k=-\infty}^{\infty} k p_{n,k} q_{n,-k} = -\mathrm{i}2\pi \sum_{k=-\infty}^{\infty} k p_{n,k} q_{n,k}^*. \end{aligned} \tag{31}$$

At this point, we move to Heisenberg’s matrix formalism and replace $p_{n,k}q_{n,k}^*$ with $p_{n,n-k}q_{n,n-k}^*$. This is because the various “states” of our classical one-dimensional oscillator might be expected to radiate frequencies that are integer multiples of $\omega_n$, specified up to this point by $k\omega_n$. However, the classically expected frequency $k\omega_n$ now goes over to $\omega_{n,n-k}$, which is due to a transition to state $n$ from state $n - k$, as visualized in Fig. 1. This means that the index $k$ of our classical Fourier coefficients $q_{n,k}$ and $p_{n,k}$ must now correspond to a state (within the hierarchy of all available states of the quantum oscillator) whose hierarchical index is $n - k$.[†] We thus rewrite Eq. (31) as

$$\mathcal{S} = -\mathrm{i}2\pi \sum_{k=-\infty}^{\infty} k p_{n,n-k} q_{n,n-k}^*. \tag{32}$$

Now that the coefficients $p_{n,n-k}$ and $q_{n,n-k}^*$ represent the ‘transition amplitudes’ in accordance with Heisenberg’s matrix mechanics nomenclature, we can write $q_{n,n-k}^* = q_{n-k,n}$ and, therefore,

$$\mathcal{S} = -\mathrm{i}2\pi \sum_{k=-\infty}^{\infty} k p_{n,n-k} q_{n-k,n}. \tag{33}$$

Born and Jordan, following Heisenberg’s approach, proceeded to differentiate the above equation with respect to $n$. While differentiation with respect to a discrete quantum number raises legitimate mathematical concerns, the procedure can be justified *a posteriori* by the self-consistency of the resulting commutation relation and its agreement with experimental predictions. Considering that, in the context of the Bohr-Sommerfeld models of hydrogenic atoms, $\mathcal{S} = nh$, with $h$ being the Planck constant, differentiation of Eq. (33) with respect to $n$ yields

---

[†] The real-valued functions $q(t)$ and $p(t)$ represent the one-dimensional position and linear momentum of the particle along the $q$-axis, respectively. This means that the frequency $\omega_n$ (as initially defined) is the fundamental frequency of the particle motion along the $q$-axis. However, as soon as we switch to Heisenberg’s matrix formalism, we have to reinterpret $\omega_n$ as the radiated optical frequency pertaining to an atomic transition from state $n$ to state $n - 1$. In other words, $\omega_n$ is no longer the mechanical oscillation frequency of the particle but, rather, the energy gap (divided by $\hbar$) between the oscillating particle’s quantized states $n$ and $n - 1$. This radical conceptual reinterpretation — from a mechanical oscillation frequency to a transition frequency between quantum states — is the hallmark of Heisenberg’s deeply insightful approach to quantization.

$$h = -\mathrm{i}2\pi \sum_{k=-\infty}^{\infty} k \left( \frac{p_{n+k,n} q_{n,n+k} - p_{n,n-k} q_{n-k,n}}{k} \right) = -\mathrm{i}2\pi \sum_{k=-\infty}^{\infty} (p_{n+k,n} q_{n,n+k} - p_{n,n-k} q_{n-k,n}). \tag{34}$$

Removing (i.e., setting to zero) the terms with negative $n \pm k$ indices,[‡] now reduces Eq. (34) to

$$\boxed{\hbar = h/2\pi} \rightarrow \quad \mathrm{i}\hbar = \sum_{k=-n}^{\infty} (p_{n+k,n} q_{n,n+k}) - \sum_{k=-\infty}^{n} (p_{n,n-k} q_{n-k,n}). \tag{35}$$

Further simplifications yield

$$\mathrm{i}\hbar = \sum_{m=0}^{\infty} (q_{n,m} p_{m,n}) - \sum_{m=0}^{\infty} (p_{n,m} q_{m,n}). \tag{36}$$

This is the result obtained by Born and Jordan for the diagonal elements of the commutation matrix, namely,

$$(\tilde{q}\tilde{p} - \tilde{p}\tilde{q})_{n,n} = \sum_{m=0}^{\infty} (q_{n,m} p_{m,n} - p_{n,m} q_{m,n}) = \mathrm{i}\hbar. \tag{37}$$

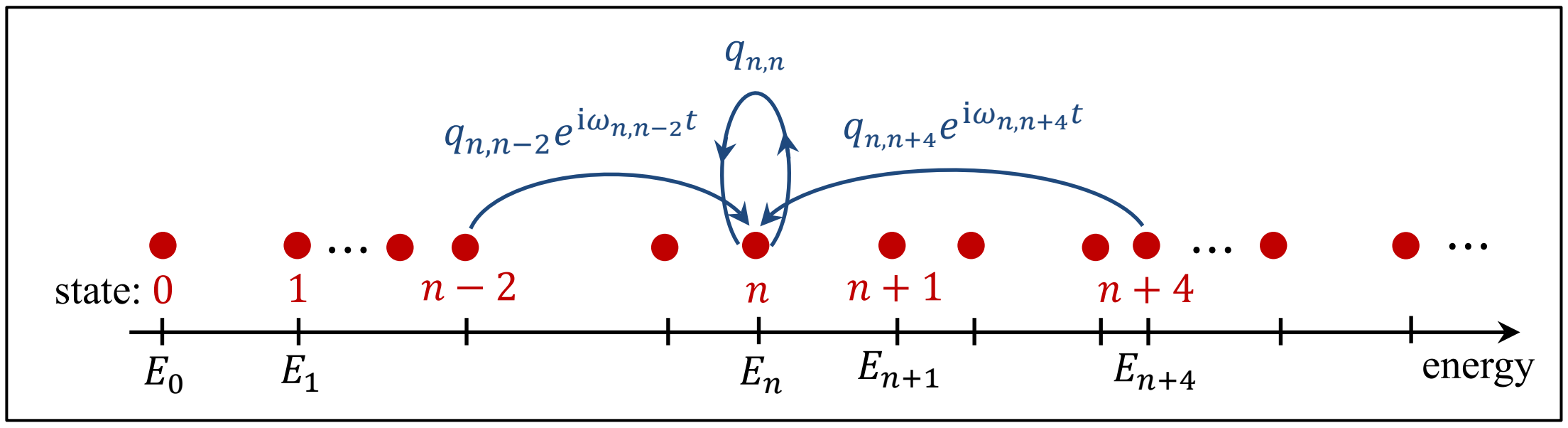

**Figure 1**. The classical position function of an oscillating particle in state $n$ is given by $q_n(t) = \sum_{k=-\infty}^{\infty} q_{n,k} e^{\mathrm{i}k\omega_n t}$, where $\omega_n$ denotes the fundamental angular frequency of the periodic motion along the one-dimensional $q$-axis, and the coefficient $q_{n,k}$ represents the Fourier amplitude of the trajectory’s $k^{\mathrm{th}}$ harmonic. Since $q_n(t)$ is real-valued, the zeroth coefficient $q_{n,0}$ is real, and the remaining coefficients satisfy the conjugation relation $q_{n,-k} = q_{n,k}^*$. In Heisenberg’s radical reinterpretation, the particle’s exact orbit is regarded as physically unobservable and is, therefore, eliminated from the theoretical description. The classical quantities are re-mapped (or reinterpreted) as follows: $k\omega_n \rightarrow \omega_{n,n-k}$, now representing the observable radiation frequency emitted or absorbed during a transition to state $n$ from state $n-k$; correspondingly, the amplitudes transform as $q_{n,k} \rightarrow q_{n,n-k}$, with their physical interpretation now shifting from that of classical Fourier coefficients to that of quantum ‘transition amplitudes’ connecting states $n$ and $n-k$. In this new (quantum) framework, $\omega_{n,n} = 0$ (i.e., no radiation is emitted or absorbed when the system remains in state $n$) and $q_{n,n}$ is strictly real. Imposing the Ritz combination principle ensures the antisymmetry $\omega_{n,n-k} = -\omega_{n-k,n}$, while requiring Hermiticity for the Heisenberg position matrix $\tilde{q}$ guarantees that $q_{n-k,n} = q_{n,n-k}^*$. For a system bounded below by a ground state at $n = 0$ (but unbounded above), the integer index $k$ is restricted to the range $(-\infty, n]$ to ensure that $n - k \geq 0$. The arrows in the figure illustrate representative transitions to state $n$: leftward (emission) and rightward (absorption).

[‡]Once the index $k$ is replaced with $n-k$ in the subscripts of both $p$ and $q$ amplitudes, we continue to allow the full range of $k$, from $-\infty$ to $\infty$. This means that $n-k$ is going to be negative when $k$ exceeds $n$. In reality, however, the Heisenberg amplitudes $q_{m,n}$ and $p_{m,n}$ must have non-negative indices — because $n = 0$ is the index of the oscillator’s ground state, below which no other state exists. Our blind substitution of $n-k$ for $k$ is, therefore, problematic, given the absence of states with a negative index $n-k$. This concern about the negative values of $n-k$ in Eq. (34) is rooted in the fact that all the terms in the sum (i.e., sum over all $k$ from $-\infty$ to $\infty$) are initially allowed. Upon differentiating with respect to $n$, some negative indices $n-k$ shift into non-negative territory (when $n-k$ moves up to become $n$), while the counterpart of such terms (i.e., the second term in the expression of the discrete derivative with respect to $n$) retains its negative index $n-k$. Ultimately, all terms with negative indices are discarded, rendering the differentiation with respect to $n$ inherently heuristic.

To prove that all off-diagonal elements of the commutator $[\tilde{q}, \tilde{p}] = \tilde{q}\tilde{p} - \tilde{p}\tilde{q}$ are exactly zero, Born and Jordan showed that the time-derivative of $[\tilde{q}, \tilde{p}]$ vanishes. Recall that the diagonal elements of the commutator matrix are constants, and that the time-dependence factor of the $(m, n)^{\text{th}}$ off-diagonal element is $e^{\mathrm{i}\omega_{m,n}t}$. Consequently, if $\omega_{m,n} \neq 0$ for all $m \neq n$, and if the time derivative of $[\tilde{q}, \tilde{p}]$ can be shown to equal zero, one can conclude that all off-diagonal elements of $[\tilde{q}, \tilde{p}]$ are zero. We write

$$\frac{\mathrm{d}}{\mathrm{d}t}[\tilde{q}, \tilde{p}] = \dot{\tilde{q}}\tilde{p} + \tilde{q}\dot{\tilde{p}} - \dot{\tilde{p}}\tilde{q} - \tilde{p}\dot{\tilde{q}}. \tag{38}$$

Substitution from the equations of motion, Eqs.(27a) and (27b), now yields

$$\frac{\mathrm{d}}{\mathrm{d}t}[\tilde{q}, \tilde{p}] = (\tilde{p}/m)\tilde{p} - \tilde{q}[\mathrm{d}\phi(\tilde{q})/\mathrm{d}\tilde{q}] + [\mathrm{d}\phi(\tilde{q})/\mathrm{d}\tilde{q}]\tilde{q} - \tilde{p}(\tilde{p}/m). \tag{39}$$

The right-hand side of Eq.(39) vanishes since $[\tilde{q}, \tilde{q}] = 0$, $[\tilde{p}, \tilde{p}] = 0$, and $\phi(\tilde{q})$ can be written as a power series in $\tilde{q}$. The complete form of the commutator of $\tilde{q}$ and $\tilde{p}$ is thus found to be

$$[\tilde{q}, \tilde{p}] = \mathrm{i}\hbar\tilde{\mathbb{I}}. \tag{40}$$

In a more general setting, where the Hamiltonian is expandable in a power series as $H(\tilde{q}, \tilde{p}) = \sum_{r,s} a_{r,s}\tilde{q}^r\tilde{p}^s$, it is shown in Sec.7 below that $\dot{\tilde{q}} = [\tilde{q}, H]/\mathrm{i}\hbar$ and $\dot{\tilde{p}} = [\tilde{p}, H]/\mathrm{i}\hbar$. Consequently,

$$\begin{aligned}
\frac{\mathrm{d}}{\mathrm{d}t}[\tilde{q}, \tilde{p}] &= ([\tilde{q}, H]\tilde{p} + \tilde{q}[\tilde{p}, H] - [\tilde{p}, H]\tilde{q} - \tilde{p}[\tilde{q}, H])/\mathrm{i}\hbar \\
&= (\cancel{\tilde{q}H\tilde{p}} - H\tilde{q}\tilde{p} + \tilde{q}\tilde{p}H - \cancel{\tilde{q}H\tilde{p}} - \cancel{\tilde{p}H\tilde{q}} + H\tilde{p}\tilde{q} - \tilde{p}\tilde{q}H + \cancel{\tilde{p}H\tilde{q}})/\mathrm{i}\hbar \\
&= \{(\tilde{q}\tilde{p} - \tilde{p}\tilde{q})H - H(\tilde{q}\tilde{p} - \tilde{p}\tilde{q})\}/\mathrm{i}\hbar = H - H = 0.
\end{aligned} \tag{41}$$

This, of course, would be a circular argument for the vanishing of the off-diagonal elements of $[\tilde{q}, \tilde{p}]$, considering that the results of Sec.7 are firmly rooted in the assumption that $[\tilde{q}, \tilde{p}] = \mathrm{i}\hbar\tilde{\mathbb{I}}$. Nevertheless, Eq.(41) demonstrates the self-consistency of the postulated commutator. In their September 1925 paper,[3] Born and Jordan postulated that all diagonal elements of $[\tilde{q}, \tilde{p}]$ equal $\mathrm{i}\hbar$, then proceeded to prove the vanishing of the off-diagonal elements of the matrix. For Hamiltonians of the type $H(\tilde{q}, \tilde{p}) = H_1(\tilde{p}) + H_2(\tilde{q})$, the proof is along the same lines as those given via Eqs.(38)–(40). However, the vanishing of the off-diagonal elements of $[\tilde{q}, \tilde{p}]$ is far more general and was proven for cases where $H(\tilde{q}, \tilde{p})$ is expressible as a linear combination of terms such as $\tilde{q}^r\tilde{p}^s$. This will be demonstrated in the following section.

**6. Matrix calculus**. In the more general case when $H(\tilde{q}, \tilde{p}) = \sum_{r,s} a_{r,s}\tilde{q}^r\tilde{p}^s$, Born and Jordan proved that the off-diagonal elements of the canonical commutator continue to vanish.[3] The proof required a clever definition of the partial derivatives of $\tilde{q}^r\tilde{p}^s$ with respect to $\tilde{q}$ and $\tilde{p}$. This was necessary because, unlike in conventional calculus, the order of factors in a matrix product matters. It was also imperative to ensure that physical observables constructed from products of matrices remain Hermitian, since neither $\tilde{q}\tilde{p}$ nor $\tilde{p}\tilde{q}$ is individually Hermitian despite the Hermiticity of $\tilde{q}$ and $\tilde{p}$ separately. The Born–Jordan differentiation rule not only accounted for the non-commutativity of matrix products but also yielded partial derivatives that were automatically Hermitian. The partial derivatives of $\tilde{q}^r\tilde{p}^s$ are computed as follows: (i) Write the product as $\tilde{q}\tilde{q}\cdots\tilde{q}\tilde{p}\tilde{p}\cdots\tilde{p}$, then, proceeding from left to right, differentiate each factor in succession (with respect to $\tilde{q}$ or $\tilde{p}$, as the case may be) using $\partial\tilde{q}/\partial\tilde{q} = 1$, $\partial\tilde{q}/\partial\tilde{p} = 0$, $\partial\tilde{p}/\partial\tilde{q} = 0$, and $\partial\tilde{p}/\partial\tilde{p} = 1$. (ii) Skip the terms whose partial derivatives are zero. (iii) When the partial derivative of a term equals 1, remove that factor and cyclically relocate the entire block sequence of $\tilde{q}s$ and $\tilde{p}s$ that originally preceded it to the rightmost and of the remaining sequence. The following example for the specific case of $H = \tilde{q}^3\tilde{p}^5$ should clarify this recipe for partial differentiation:

$$\dot{\tilde{p}} = -\partial(\tilde{q}^3\tilde{p}^5)/\partial\tilde{q} = -\partial(\tilde{q}\tilde{q}\tilde{q}\tilde{p}\tilde{p}\tilde{p}\tilde{p}\tilde{p})/\partial\tilde{q} = -(\tilde{q}^2\tilde{p}^5 + \tilde{q}\tilde{p}^5\tilde{q} + \tilde{p}^5\tilde{q}^2), \tag{42}$$

$$\dot{\tilde{q}} = \partial(\tilde{q}^3\tilde{p}^5)/\partial\tilde{p} = \partial(\tilde{q}\tilde{q}\tilde{q}\tilde{p}\tilde{p}\tilde{p}\tilde{p}\tilde{p})/\partial\tilde{p} = \tilde{p}^4\tilde{q}^3 + \tilde{p}^3\tilde{q}^3\tilde{p} + \tilde{p}^2\tilde{q}^3\tilde{p}^2 + \tilde{p}\tilde{q}^3\tilde{p}^3 + \tilde{q}^3\tilde{p}^4. \tag{43}$$

Continuing with this example, the four terms on the right-hand side of Eq.(38) can now be grouped in pairs, then evaluated in light of Eqs.(42) and (43), as follows:

$$\tilde{q}\dot{\tilde{p}} - \dot{\tilde{p}}\tilde{q} = -(\tilde{q}^3\tilde{p}^5 + \cancel{\tilde{q}^2\tilde{p}^5\tilde{q}} + \cancel{\tilde{q}\tilde{p}^5\tilde{q}^2}) + (\cancel{\tilde{q}^2\tilde{p}^5 q} + \cancel{\tilde{q}\tilde{p}^5\tilde{q}^2} + \tilde{p}^5\tilde{q}^3) = \tilde{p}^5\tilde{q}^3 - \tilde{q}^3\tilde{p}^5. \tag{44}$$

$$\begin{aligned} \dot{\tilde{q}}\tilde{p} - \tilde{p}\dot{\tilde{q}} = {} & \cancel{\tilde{p}^4\tilde{q}^3\tilde{p}} + \cancel{\tilde{p}^3\tilde{q}^3\tilde{p}^2} + \cancel{\tilde{p}^2\tilde{q}^3\tilde{p}^3} + \cancel{\tilde{p}\tilde{q}^3\tilde{p}^4} + \tilde{q}^3\tilde{p}^5 \\ & -(\tilde{p}^5\tilde{q}^3 + \cancel{\tilde{p}^4\tilde{q}^3\tilde{p}} + \cancel{\tilde{p}^3\tilde{q}^3\tilde{p}^2} + \cancel{\tilde{p}^2\tilde{q}^3\tilde{p}^3} + \cancel{\tilde{p}\tilde{q}^3\tilde{p}^4}) = \tilde{q}^3\tilde{p}^5 - \tilde{p}^5\tilde{q}^3. \end{aligned} \tag{45}$$

The right-hand sides of Eqs.(44) and (45) are seen to add up to zero, confirming, in accordance with Eq.(38), that $\mathrm{d}[\tilde{q}, \tilde{p}]/\mathrm{d}t = 0$. It is not difficult to demonstrate the generality of the Born–Jordan differentiation rule for all positive-integer exponents $r$ and $s$ of $\tilde{q}^r\tilde{p}^s$, and also that the end result holds for linear sums of such products as well. This completes the more general proof of validity of the canonical commutator of Eq.(40).

It is now easy to verify that $\partial(\tilde{q}^r\tilde{p}^s)/\partial\tilde{q} = \partial(\tilde{p}^s\tilde{q}^r)/\partial\tilde{q}$, and that a similar identity holds for the partial derivatives of the monomial with respect to $\tilde{p}$ as well. It is also interesting to note that symmetrization (or proper ordering) of $\tilde{q}^r\tilde{p}^s$ does not alter its partial derivatives. For instance, one can symmetrize a term such as $\tilde{q}^2\tilde{p}^3$ as $(\tilde{q}^2\tilde{p}^3 + \tilde{q}\tilde{p}^3\tilde{q} + \tilde{p}^3\tilde{q}^2)/3$ or, alternatively, as $(\tilde{q}^2\tilde{p}^3 + \tilde{p}\tilde{q}^2\tilde{p}^2 + \tilde{p}^2\tilde{q}^2\tilde{p} + \tilde{p}^3\tilde{q}^2)/4$. In both cases, the partial derivatives of the symmetrized expressions (with respect to either $\tilde{q}$ or $\tilde{p}$) coincide with those of the monomial $\tilde{q}^2\tilde{p}^3$ (or, equivalently, of $\tilde{p}^3\tilde{q}^2$), as can be seen below.

$$\partial(\tilde{q}^2\tilde{p}^3)/\partial\tilde{p} = \partial(\tilde{q}^2\tilde{p}\tilde{p}\tilde{p})/\partial\tilde{p} = \tilde{p}^2\tilde{q}^2 + \tilde{p}\tilde{q}^2\tilde{p} + \tilde{q}^2\tilde{p}^2, \tag{46}$$

$$\partial(\tilde{p}^3\tilde{q}^2)/\partial\tilde{p} = \partial(\tilde{p}\tilde{p}\tilde{p}\tilde{q}^2)/\partial\tilde{p} = \tilde{p}^2\tilde{q}^2 + \tilde{p}\tilde{q}^2\tilde{p} + \tilde{q}^2\tilde{p}^2, \tag{47}$$

$$\begin{aligned} \frac{\partial}{\partial\tilde{p}}(\tilde{q}^2\tilde{p}^3 + \tilde{q}\tilde{p}^3\tilde{q} + \tilde{p}^3\tilde{q}^2)/3 = {} & \tfrac{1}{3}[(\tilde{p}^2\tilde{q}^2 + \tilde{p}\tilde{q}^2\tilde{p} + \tilde{q}^2\tilde{p}^2) + (\tilde{p}^2\tilde{q}^2 + \tilde{p}\tilde{q}^2\tilde{p} + \tilde{q}^2\tilde{p}^2) \\ & +(\tilde{p}^2\tilde{q}^2 + \tilde{p}\tilde{q}^2\tilde{p} + \tilde{q}^2\tilde{p}^2)] = \tilde{p}^2\tilde{q}^2 + \tilde{p}\tilde{q}^2\tilde{p} + \tilde{q}^2\tilde{p}^2. \end{aligned} \tag{48}$$

$$\begin{aligned} \frac{\partial}{\partial\tilde{p}}(\tilde{q}^2\tilde{p}^3 + \tilde{p}\tilde{q}^2\tilde{p}^2 + \tilde{p}^2\tilde{q}^2\tilde{p} + \tilde{p}^3\tilde{q}^2)/4 = {} & \tfrac{1}{4}[(\tilde{p}^2\tilde{q}^2 + \tilde{p}\tilde{q}^2\tilde{p} + \tilde{q}^2\tilde{p}^2) + (\tilde{q}^2\tilde{p}^2 + \tilde{p}^2\tilde{q}^2 + \tilde{p}\tilde{q}^2\tilde{p}) \\ & +(\tilde{p}\tilde{q}^2\tilde{p} + \tilde{q}^2\tilde{p}^2 + \tilde{p}^2\tilde{q}^2) + (\tilde{p}^2\tilde{q}^2 + \tilde{p}\tilde{q}^2\tilde{p} + \tilde{q}^2\tilde{p}^2)] = \tilde{p}^2\tilde{q}^2 + \tilde{p}\tilde{q}^2\tilde{p} + \tilde{q}^2\tilde{p}^2. \end{aligned} \tag{49}$$

Note that we are *not* suggesting here that the two symmetrized versions of $\tilde{q}^2\tilde{p}^3$ are equivalent; only that their partial derivatives are the same — and also the same as that of the unsymmetrized monomial. In the next section, we see that the two symmetrized versions of $\tilde{q}^r\tilde{p}^s$ are indeed equivalent, but that is only after $\tilde{q}$ and $\tilde{p}$ are assumed to satisfy the canonical commutation relation.

**7. Heisenberg’s equation of motion in one-dimensional space**. The canonical commutation relation $[\tilde{q}, \tilde{p}] = \mathrm{i}\hbar\tilde{\mathbb{I}}$ is the cornerstone of Heisenberg’s theory, as elaborated in the Born–Jordan paper.[3] (To simplify the notation, the tilde ~ previously placed over $q$ and $p$ to distinguish matrices from scalars will henceforth be omitted.) For the pair $q, p$ of canonical variables, the following identities are readily established:

$$
\begin{aligned}
qp^n &= (pq + \mathrm{i}\hbar)p^{n-1} = pqp^{n-1} + \mathrm{i}\hbar p^{n-1} = p(pq + \mathrm{i}\hbar)p^{n-2} + \mathrm{i}\hbar p^{n-1} \\
&= p^2qp^{n-2} + \mathrm{i}2\hbar p^{n-1} = \cdots = p^nq + \mathrm{i}n\hbar p^{n-1} \quad \rightarrow \quad [q, p^n] = \mathrm{i}n\hbar p^{n-1},
\end{aligned} \tag{50}
$$

$$
\begin{aligned}
pq^n &= (qp - \mathrm{i}\hbar)q^{n-1} = qpq^{n-1} - \mathrm{i}\hbar q^{n-1} = q(qp - \mathrm{i}\hbar)q^{n-2} - \mathrm{i}\hbar q^{n-1} \\
&= q^2pq^{n-2} - \mathrm{i}2\hbar q^{n-1} = \cdots = q^np - \mathrm{i}n\hbar q^{n-1} \quad \rightarrow \quad [p, q^n] = -\mathrm{i}n\hbar q^{n-1}.
\end{aligned} \tag{51}
$$

Repeated use of the identity $[q, p^m] = \mathrm{i}m\hbar p^{m-1}$ obtained in Eq.(50) now yields

$$
\begin{aligned}
q^np^m &= q^{n-1}qp^m = q^{n-1}(p^mq + \mathrm{i}m\hbar p^{m-1}) = q^{n-2}(p^mq + \mathrm{i}m\hbar p^{m-1})q + \mathrm{i}m\hbar q^{n-1}p^{m-1} \\
&= q^{n-3}(p^mq + \mathrm{i}m\hbar p^{m-1})q^2 + \mathrm{i}m\hbar(q^{n-2}p^{m-1}q + q^{n-1}p^{m-1}) \\
&\quad \vdots \\
&= p^mq^n + \mathrm{i}m\hbar \sum_{k=0}^{n-1} q^{n-1-k}p^{m-1}q^k.
\end{aligned} \tag{52}
$$

Similarly, repeated use of the identity $[p, q^n] = -\mathrm{i}n\hbar q^{n-1}$ obtained in Eq.(51) yields

$$
\begin{aligned}
p^mq^n &= p^{m-1}pq^n = p^{m-1}(q^np - \mathrm{i}n\hbar q^{n-1}) = p^{m-2}(q^np - \mathrm{i}n\hbar q^{n-1})p - \mathrm{i}n\hbar p^{m-1}q^{n-1} \\
&= p^{m-3}(q^np - \mathrm{i}n\hbar q^{n-1})p^2 - \mathrm{i}n\hbar(p^{m-2}q^{n-1}p + p^{m-1}q^{n-1}) \\
&\quad \vdots \\
&= q^np^m - \mathrm{i}n\hbar \sum_{k=0}^{m-1} p^{m-1-k}q^{n-1}p^k.
\end{aligned} \tag{53}
$$

These identities reveal that $[q^n, p^m]$ can be expanded as $\mathrm{i}m\hbar \sum_{k=0}^{n-1} q^{n-1-k}p^{m-1}q^k$ or, equivalently, as $\mathrm{i}n\hbar \sum_{k=0}^{m-1} p^{m-1-k}q^{n-1}p^k$. Consequently, ordering[§] the monomial $p^{m-1}q^{n-1}$ by either of the following prescriptions should be legitimate, as they yield the same commutator of $q^n$ and $p^m$, namely, $[q^n, p^m] = \mathrm{i}mn\hbar p^{m-1}q^{n-1}$.

$$
p^{m-1}q^{n-1} \quad \rightarrow \quad n^{-1} \sum_{k=0}^{n-1} q^{n-1-k}p^{m-1}q^k, \tag{54}
$$

$$
p^{m-1}q^{n-1} \quad \rightarrow \quad m^{-1} \sum_{k=0}^{m-1} p^{m-1-k}q^{n-1}p^k. \tag{55}
$$

The commutator of $q$ with the monomial $q^rp^s$, the latter ordered in accordance with Eq.(54), can now be shown to be proportional to the partial derivative of $q^rp^s$ with respect to $p$, as follows:

$$
\begin{aligned}
\left[q, \frac{1}{r+1} \sum_{k=0}^{r} q^{r-k}p^sq^k\right] &= \frac{1}{r+1}\left(\sum_{k=0}^{r} q^{r+1-k}p^sq^k - \sum_{k=0}^{r} q^{r-k}p^sq^{k+1}\right) \\
\boxed{\text{intermediate terms cancel out}} \rightarrow &= (q^{r+1}p^s - p^sq^{r+1})/(r + 1) \\
\boxed{\text{invoking Eq.(53)}} \rightarrow &= \mathrm{i}\hbar \sum_{k=0}^{s-1} p^{s-1-k}q^rp^k = \mathrm{i}\hbar \frac{\partial(q^rp^s)}{\partial p}.
\end{aligned} \tag{56}
$$

Similarly, the commutator of $p$ with the monomial $q^rp^s$ (properly ordered in accordance with Eq.(55)), is proportional to the partial derivative of $q^rp^s$ with respect to $q$; that is,

---

[§] The Born–Jordan ordering was later found to be one of several possible mappings of the function $q^rp^s$. The completely symmetric Weyl ordering, for instance, maps $q^2p^2$ to $(q^2p^2 + qp^2q + qpqp + pq^2p + pqpq + p^2q^2)/6$. This alternative mapping, however, does *not* reproduce the specific differentiation rules of Born and Jordan, Eqs.(56) and (57), as it does not preserve the direct identity between the matrix commutator and the classical partial derivatives for higher-order monomials.

$$\left[p, \frac{1}{s+1}\sum_{k=0}^{s} p^k q^r p^{s-k}\right] = \frac{1}{s+1}\left(\sum_{k=0}^{s} p^{k+1} q^r p^{s-k} - \sum_{k=0}^{s} p^k q^r p^{s+1-k}\right)$$

$$\boxed{\text{intermediate terms cancel out}} \rightarrow \; = \frac{1}{s+1}\left(p^{s+1} q^r - q^r p^{s+1}\right)$$

$$\boxed{\text{invoking Eq.(52)}} \rightarrow \; = -\mathrm{i}\hbar \sum_{k=0}^{r-1} q^{r-1-k} p^s q^k = -\mathrm{i}\hbar \frac{\partial(q^r p^s)}{\partial q}. \tag{57}$$

Any observable, or dynamical variable, $A(q,p)$ expressible as $\sum_{r,s} a_{r,s} q^r p^s$ inherits its dynamical properties from the canonical commutation relation between $q$ and $p$. In particular, the one-dimensional Hamiltonian $H(q,p)$, whose partial derivatives with respect to $p$ and $q$ are known to be $\dot{q}$ and $-\dot{p}$, respectively, satisfies the following identities in accordance with Eqs.(56) and (57):

$$\dot{q} = \partial H/\partial p = [q, H]/\mathrm{i}\hbar, \tag{58}$$

$$\dot{p} = -\partial H/\partial q = [p, H]/\mathrm{i}\hbar. \tag{59}$$

We proceed to extend the above dynamic equations for the variables $q$ and $p$ to the general observable $A(q,p) = \sum_{r,s} a_{r,s} q^r p^s$, with the goal of finally arriving at the Heisenberg equation of motion, namely,

$$\dot{A}(q,p) = [A, H]/\mathrm{i}\hbar. \tag{60}$$

The stepwise generalization of the simplest equations of motion, Eqs.(58) and (59), starts by assuming that a pair of arbitrary functions $u(q,p)$ and $v(q,p)$ satisfy their respective equations of motion; that is, $\dot{u} = [u, H]/\mathrm{i}\hbar$ and $\dot{v} = [v, H]/\mathrm{i}\hbar$. We will then have

$$(\dot{uv}) = \dot{u}v + u\dot{v} = ([u,H]v + u[v,H])/\mathrm{i}\hbar = (\cancel{uHv} - Huv + uvH - \cancel{uHv})/\mathrm{i}\hbar = [uv, H]/\mathrm{i}\hbar. \tag{61}$$

Thus, starting with $q$ and $p$ as the initial functions $u$ and $v$, any and all monomial functions $q^r p^s$ can be shown to satisfy the corresponding equation of motion. Applying the principle of linear superposition to such monomials then yields the Heisenberg equation of motion, Eq.(60).

**8. Heisenberg’s Hamiltonian and the solution of matrix mechanics for the harmonic oscillator**. An important consequence of Eq.(60) is that $\dot{H}(q,p) = 0$. Thus, assuming that $\omega_{m,n} \neq 0$ for $m \neq n$, the matrix $H$ must be diagonal, having constant (i.e., time-independent) diagonal elements $H_{n,n}$. Following Heisenberg’s prescription, Born and Jordan identified $H_{n,n}$ with the energy of the oscillator in stationary state $n$. They then applied Eq.(60) to the variable $q$, arriving at

$$\dot{q} = [q, H]/\mathrm{i}\hbar \quad \rightarrow \quad \mathrm{i}\omega_{m,n} q_{m,n} e^{\mathrm{i}\omega_{m,n}t} = \left(q_{m,n} e^{\mathrm{i}\omega_{m,n}t} H_{n,n} - H_{m,m} q_{m,n} e^{\mathrm{i}\omega_{m,n}t}\right)/\mathrm{i}\hbar$$

$$\rightarrow \quad H_{m,m} - H_{n,n} = \hbar\omega_{m,n}. \tag{62}$$

The same result would be obtained if Eq.(60) were applied to the variable $p$ instead of $q$. Equation (62) confirms the Bohr condition that the transition frequency $\omega_{m,n}$ between states $m$ and $n$ equals the energy gap $H_{m,m} - H_{n,n}$ between the states divided by $\hbar$.

For a one-dimensional harmonic oscillator with Hamiltonian $H = (p^2/2m) + ½m\omega^2 q^2$, the classical equations of motion are given by Eqs.(27a) and (27b) as $\dot{q} = p/m$ and $\dot{p} = -m\omega^2 q$, leading to $\ddot{q} + \omega^2 q = 0$. Substituting the matrix $\tilde{q}$ of Eq.(25) into this differential equation, we find

$$(-\omega_{m,n}^2 + \omega^2) q_{m,n} e^{\mathrm{i}\omega_{m,n}t} = 0. \tag{63}$$

This equation yields $q_{m,n} = 0$, unless $\omega_{m,n} = \pm\omega$, in which case $q_{m,n}$ is arbitrary. With an eye toward the Hermiticity of the matrix $\tilde{q}$, we let $\omega_{n,n-1} = \omega$, $\omega_{n,n+1} = -\omega$, and $q_{m,n} = 0$ unless $m = n \pm 1$. Next, we invoke the canonical commutation relation $qp - pq = \mathrm{i}\hbar\mathbb{I}$, the diagonal elements of which yield

$$q_{n,n-1}(-\mathrm{i}m\omega q_{n-1,n}) + q_{n,n+1}(\mathrm{i}m\omega q_{n+1,n}) - (\mathrm{i}m\omega q_{n,n-1})q_{n-1,n} - (-\mathrm{i}m\omega q_{n,n+1})q_{n+1,n} = \mathrm{i}\hbar. \tag{64}$$

Recalling that $q_{n,n\pm1} = q_{n\pm1,n}^*$ (due to Hermiticity of $\tilde{q}$), the above equation simplifies to

$$|q_{n,n+1}|^2 - |q_{n,n-1}|^2 = \hbar/(2m\omega). \tag{65}$$

Since $n = 0$ is the ground state, the transition amplitude $q_{0,-1}$ is zero. Equation (65) then yields $|q_{0,1}| = |q_{1,0}^*| = \sqrt{\hbar/(2m\omega)}$. Substitution into Eq.(65) now yields $|q_{1,2}| = |q_{2,1}^*| = \sqrt{2\hbar/(2m\omega)}$. Repeating this procedure, we obtain the general formula $|q_{n-1,n}| = |q_{n,n-1}^*| = \sqrt{n\hbar/(2m\omega)}$.

We can now compute the energies of the various states of the harmonic oscillator by evaluating the diagonal elements of the Hamiltonian matrix $H = (p^2/2m) + ½m\omega^2 q^2$, as follows:

$$\begin{aligned}
H_{n,n} &= \left[(\mathrm{i}m\omega q_{n,n-1})(-\mathrm{i}m\omega q_{n-1,n}) + (-\mathrm{i}m\omega q_{n,n+1})(\mathrm{i}m\omega q_{n+1,n})\right]/2m \\
&\quad + ½m\omega^2(q_{n,n-1}q_{n-1,n} + q_{n,n+1}q_{n+1,n}) \\
&= m\omega^2\left(|q_{n,n-1}|^2 + |q_{n,n+1}|^2\right) = m\omega^2\,[n\hbar + (n+1)\hbar]/(2m\omega) = (n + ½)\hbar\omega.
\end{aligned} \tag{66}$$

The energy levels are seen to be $n\hbar\omega$, augmented by the ground level (or vacuum) energy $½\hbar\omega$.

**9. Poisson brackets and canonical quantization**. Shortly after receiving an advance proof of Heisenberg’s landmark 1925 paper, Paul Dirac, then a graduate student at Cambridge University, discovered a fundamental relation linking the commutators of the new quantum mechanics directly to the Poisson brackets of classical physics. This breakthrough demonstrated that the non-commutative algebra of quantum observables (or dynamical variables) is deeply rooted in the classical Lagrange–Hamilton framework of Newtonian mechanics. By establishing this direct mathematical bridge, Dirac’s elegant approach provided a universal method for canonical quantization, bypassing the cumbersome matrix calculus being developed simultaneously by Born and Jordan in Göttingen.

Consider the observable $A(q, p, t)$, where $q = (q_1, q_2, \cdots, q_n)$ and $p = (p_1, p_2, \cdots, p_n)$ are the canonical positions and momenta of a dynamical system. The derivative of $A$ with respect to the time $t$ is given by

Poisson bracket

$$\dot{A}(q, p, t) = \frac{\partial A}{\partial t} + \sum_{r=1}^{n}\left(\frac{\partial A}{\partial q_r}\dot{q}_r + \frac{\partial A}{\partial p_r}\dot{p}_r\right) = \frac{\partial A}{\partial t} + \sum_{r=1}^{n}\left(\frac{\partial A}{\partial q_r}\frac{\partial H}{\partial p_r} - \frac{\partial A}{\partial p_r}\frac{\partial H}{\partial q_r}\right) = \frac{\partial A}{\partial t} + \{A, H\}. \tag{67}$$

The Poisson brackets can be similarly defined for any pair of observables, $A$ and $B$, as follows:

$$\{A, B\} = \sum_{r=1}^{n}\left(\frac{\partial A}{\partial q_r}\frac{\partial B}{\partial p_r} - \frac{\partial A}{\partial p_r}\frac{\partial B}{\partial q_r}\right). \tag{68}$$

The following properties of the Poisson brackets are readily verified:

$$\{A, B\} = -\{B, A\}, \tag{69}$$

$$\{A, B + C\} = \{A, B\} + \{A, C\}, \tag{70}$$

$$\{A + B, C\} = \{A, C\} + \{B, C\}, \tag{71}$$

$$\{A, BC\} = \{A, B\}C + B\{A, C\}, \tag{72}$$

$$\{AB, C\} = \{A, C\}B + A\{B, C\}. \tag{73}$$

The Poisson brackets also satisfy the following Jacobi identity (proven in Appendix A):

$$\{A, \{B, C\}\} + \{B, \{C, A\}\} + \{C, \{A, B\}\} = 0. \tag{74}$$

Note that the placement of factors in Eqs.(72) and (73) has been chosen to mirror the ordering that will become significant once the variables are promoted to non-commuting operators. Next, we examine the Poisson bracket of $AB$ and $CD$ by expanding $\{AB, CD\}$ in two different ways using Eqs.(72) and (73), as follows:

i)
$$\{AB, CD\} = \{A, CD\}B + A\{B, CD\} = (\{A, C\}D + C\{A, D\})B + A(\{B, C\}D + C\{B, D\}), \tag{75}$$

ii)
$$\{AB, CD\} = \{AB, C\}D + C\{AB, D\} = (\{A, C\}B + A\{B, C\})D + C(\{A, D\}B + A\{B, D\}). \tag{76}$$

Upon equating the right-hand sides of Eqs.(75) and (76), we arrive at

$$\{A, C\}DB + \cancel{C\{A, D\}B} + \cancel{A\{B, C\}D} + AC\{B, D\} = \{A, C\}BD + \cancel{A\{B, C\}D} + \cancel{C\{A, D\}B} + CA\{B, D\}$$

$$\rightarrow \quad (AC - CA)\{B, D\} = \{A, C\}(BD - DB) \quad \rightarrow \quad [A, C]\{B, D\} = \{A, C\}[B, D]. \tag{77}$$

Considering that the variables $A, B, C,$ and $D$ are independent of one another, the identity in Eq.(77) can be satisfied by positing a universal proportionality between commutators and Poisson brackets: $[A, C] = \alpha\{A, C\}$ and $[B, D] = \alpha\{B, D\}$, where $\alpha$ is a system-independent constant. In classical mechanics, where all observables commute, $\alpha = 0$ trivially. Dirac’s bold conjecture was that, in the quantum domain, $\alpha = \mathrm{i}\hbar$ — a heuristic leap motivated by the structural analogy between the algebra of Poisson brackets and that of quantum commutators, also supported by its consistency with the correspondence principle in the limit of large quantum numbers.[5] Since quantum-mechanical operators are Hermitian, their commutators are necessarily anti-Hermitian, which explains the purely imaginary nature of the proportionality constant $\alpha$. The constant $\hbar$ was picked by Dirac to ensure agreement between quantum mechanics and available experimental data at the time (e.g., spectra of hydrogenic atoms).

Note that $\hbar$ has the correct physical dimension, namely, that of $pq$, which is the dimensionality of action $\mathcal{S} = \int \mathcal{L}\mathrm{d}t$. In Dirac’s quantization scheme, one begins with a pair of classical functions $f(q, p)$ and $g(q, p)$, computes the (scalar) Poisson bracket $\{f, g\}$, then assumes $q$ and $p$ are matrices, which makes $f$ and $g$ matrices as well. The commutator of the resulting matrices (or operators) $f$ and $g$ is subsequently postulated as $[f, g] = \mathrm{i}\hbar\{f, g\}$.

Given that $\{q_r, q_s\} = 0$, $\{p_r, p_s\} = 0$, and $\{q_r, p_s\} = \delta_{r,s}$, the fundamental commutation relations involving canonical position and momentum operators in quantum mechanics are thus found to be $[\hat{q}_r, \hat{q}_s] = [\hat{p}_r, \hat{p}_s] = 0$ and $[\hat{q}_r, \hat{p}_s] = \mathrm{i}\hbar\delta_{r,s}\hat{\mathbb{I}}$.

**10. Concluding remarks**. Having established the mathematical foundations, we now place these developments in their historical context. In late May 1925, Heisenberg suffered a massive attack of hay fever. His face was so swollen that he could barely see. To escape the pollen, he took a leave of absence from Göttingen and fled to Helgoland, a barren, treeless island in the North Sea. Freed from his teaching duties, he walked the rocky coast, memorized Goethe’s poetry, and focused on calculating the energy states of an anharmonic oscillator. He discarded electron orbits entirely; instead, he represented physical quantities like position and momentum using arrays of ‘transition amplitudes’ between energy states.

Heisenberg feared that his non-commutative multiplication rule might prove incompatible with energy conservation — a failure that would invalidate his entire framework. By early June, he was ready to test his equations. In his memoir, *Physics and Beyond*, Heisenberg recalled the final, frantic night of calculation.[6] It was roughly 3:00 am when the final calculations for the energy states were completed. The energy terms turned out to be perfectly constant. The principle of conservation of energy held true. Deeply excited, he was too stimulated to sleep. He walked out into the early dawn light, climbed a rock at the southern tip of the island, and watched the sunrise. Heisenberg later wrote that he felt he was looking through the surface of atomic phenomena into a profoundly beautiful internal mathematical structure. He returned to the mainland days later with the core of his *Umdeutung* (reinterpretation) paper written.

On July 9, 1925, Heisenberg sent the completed manuscript draft of his paper to Pauli. In the accompanying cover letter (preserved in the Pauli Archive at CERN), Heisenberg expressed deep vulnerability and uncertainty about his math, famously asking Pauli to read it critically. He wrote: “*All of my wretched efforts are directed at completely killing off the concept of orbits — which, after all, cannot be observed — and replacing it with something more suitable ⋯. Perhaps those more capable than I may yet make something sensible of it.*” Pauli’s response was highly favorable and enthusiastic. His validation gave Heisenberg the confidence to pass the manuscript over to his mentor, Max Born, a few days later to decide if it was worthy of publication.

After reading Heisenberg’s draft, Born recognized that Heisenberg’s strange multiplication rules were actually the mathematics of matrices. Born wanted to rapidly formalize this into a complete theory and initially invited Pauli to collaborate with him on rewriting the framework. Pauli flatly refused; true to his reputation as the brutally honest “conscience of physics,” he was skeptical of what he saw as Göttingen’s overly pedantic, abstract mathematical formalism. He told Born that “*heavy mathematical machinery*” would ruin Heisenberg’s elegant physical intuition. Because Pauli opted out, Born recruited Pascual Jordan instead. This collaboration led directly to the “two-man work” (*Zweimännerarbeit*) of September 1925.[3] Born, Heisenberg, and Jordan subsequently followed up with a detailed sequel known as the “three-man work” (*Dreimännerarbeit*), which was submitted in November 1925 and appeared in print in February 1926.[4]

Despite his initial distaste for the matrix formalism, Pauli vindicated the theory less than a year later. In early 1926, utilizing the Laplace–Runge–Lenz vector within the matrix mechanics’ algebraic framework constructed by Heisenberg, Born, and Jordan, Pauli successfully derived the quantum spectrum of the hydrogen atom.[7] This was a major triumph, proving to the physics community that matrix mechanics was not just an abstract mathematical trick, but a highly potent, predictive physical theory.

When Heisenberg’s paper was published — and rapidly formalized by Born and Jordan into matrix mechanics — it sent shockwaves through the physics community. The reaction from Einstein was a mixture of deep fascination and profound skepticism. In a letter to his close friend Michele Besso dated December 25, 1925, Einstein reacted to the dense, abstract matrix algebra coming out of Göttingen. He wrote: “*The most interesting recent theoretical achievement is the Heisenberg–Born–Jordan quantum mechanics. A real witches’ multiplication table ⋯. Exceedingly clever, well-guarded against proof of falsity by its great complexity, but still highly unintuitive.*” To Einstein, the Göttingen matrices — where numbers did not commute — felt like a piece of baffling, magical incantation that somehow yielded the right physical answers, but obscured the underlying reality of nature. Einstein objected to the abandonment of visual, spatio-temporal models — such as waves or particle trajectories — in favor of purely abstract algebraic manipulation.

In late 1925, Paul Dirac — then a 23-year-old PhD student at Cambridge University — played a transformative role by uncovering the deepest logical connection between classical physics and the emerging quantum theory. While the German physicists in Göttingen were bogged down in the complex arithmetic of grid-like matrices, Dirac bypassed matrices altogether. He realized that the new quantum theory was actually an elegant, non-commutative abstract algebra. In August 1925, Dirac’s supervisor, Ralph Fowler, received an advance proof copy of Heisenberg’s original *Umdeutung* paper and passed it to Dirac. Initially, Dirac brushed it aside. But a few weeks later, during a solitary Sunday walk through the Cambridge countryside, a specific mathematical detail in the paper suddenly flashed in his mind: the fact that Heisenberg’s multiplication order mattered $(qp \neq pq)$. Dirac dimly recalled a concept from his classical mechanics studies called Poisson bracket. Because libraries were closed on Sundays, he spent a sleepless night waiting for morning to confirm his mathematical intuition. The very next day, Dirac checked Whittaker’s textbook, *Analytical Dynamics*, and proved his hypothesis. He discovered that the difference between multiplying quantum variables in reverse orders — known as a commutator — behaved exactly like the classical Poisson bracket. By replacing classical Poisson brackets with quantum commutators, Dirac invented Canonical Quantization. This meant that physicists did not need to discard centuries of classical mechanics formulas; they needed only to translate them into a non-commuting algebra. Using this, Dirac independently derived the famous quantum condition, $[\hat{q}, \hat{p}] = \mathrm{i}\hbar\hat{\mathbb{I}}$, without relying on the matrix formalism being developed in Göttingen.[5]

Dirac sent a copy of his work to Heisenberg in November 1925. The Göttingen physicists were stunned to find a lone British student working entirely in isolation had bypassed their cumbersome matrix arithmetic to find a cleaner, more generalized mathematical framework. Heisenberg enthusiastically wrote back to Dirac, praising his work for its beautiful mathematical clarity. By the end of 1925, due to Dirac’s contributions, quantum mechanics was transformed from a localized German anomaly into a universal algebraic language, paving the way for his eventual 1926 completion of the first ever PhD thesis on quantum mechanics.

In early 1926, just months after the “*witches’ multiplication table*” appeared, Austrian physicist Erwin Schrödinger published a radically different approach called wave mechanics.[8] Driven by Louis de Broglie’s idea that particles can act like waves,[9] Schrödinger replaced abstract matrices with a continuous differential equation: the Schrödinger equation.[8,10-12] Einstein openly praised Schrödinger’s work because it avoided the discontinuous “quantum jumps” inherent in Heisenberg’s model. Heisenberg hated the wave approach, calling its attempt at visualization “*rubbish*” (German: *Mist*, i.e., “*manure*”) in a 1926 letter to Pauli. He argued that it masked the inherently discrete, quantum nature of reality. However, the debate shifted when Schrödinger mathematically proved that matrix mechanics and wave mechanics are formally equivalent — that they represent two different mathematical languages describing one and the same physical reality (see Appendix B).[11]

In April 1926, Heisenberg traveled to Berlin to give a lecture on matrix mechanics at the physics colloquium of the University of Berlin. Einstein, who was in the audience and intrigued by the young physicist, invited the 24-year-old Heisenberg back to his apartment that evening for a private discussion. This meeting became one of the most celebrated philosophical debates in modern science, profoundly shaping Heisenberg’s worldview. Heisenberg defended his theory by appealing to the philosophy Pauli had championed: physics should only handle observable quantities (such as the wavelengths of light emitted by an atom) and ignore unobservables (like electron orbits). Heisenberg reminded his host that Einstein himself had used this exact line of reasoning — throwing out unobservable absolute time — to invent the Special Theory of Relativity. Einstein surprised Heisenberg by rejecting his own previous philosophy. He famously replied: “*Whether you can observe a thing or not depends on the theory which you use. It is the theory which decides what can be observed*.” Einstein argued that while it is practically useful to focus on observables first, a complete physical theory cannot let experimental apparatus dictate what exists. It must boldly state what is happening in nature behind the scenes.

This conversation deeply rattled Heisenberg, but it also inspired him. Over the next year, Einstein’s phrase (“*the theory decides what can be observed*”) kept echoing in his mind. In 1927, while probing the limits of what his matrix theory permitted a physicist to measure, Heisenberg realized that the formalism itself precluded simultaneous exact measurements of position and momentum. This realization led directly to his epoch-making Uncertainty Principle (Appendix C).[13]

The 1927 Solvay Conference in Brussels, officially titled “Electrons and Photons,” was the most famous turning point in modern physics. It marked the official clashing point between two foundational interpretations of quantum mechanics: the Copenhagen interpretation (led by Bohr and Heisenberg) and the deterministic realist interpretation (led by Einstein and Schrödinger). The central debate was whether quantum mechanics provided a complete, fundamental description of reality, or if it was merely an incomplete statistical stepping stone. Bohr, Heisenberg, Born, and Pauli argued that physical reality at the subatomic level is inherently probabilistic. They asserted — as the Copenhagen interpretation maintains to this day — that an electron does not possess a precise position or momentum prior to measurement, and that Heisenberg’s Uncertainty Principle represents a fundamental limit imposed by nature itself. Einstein and Schrödinger deeply rejected this inherent randomness (sparking Einstein’s famous sentiment that “*God does not play dice*”). They argued that particles must have definite positions and trajectories at all times, and that the new quantum theory was simply missing “hidden variables” that would explain away the probabilities.

While formal papers were presented during the day, the real history was made during breakfast and dinner at the Hotel Metropole, where Einstein and Bohr engaged in legendary intellectual duels. Every morning, Einstein would come to breakfast with a brilliant, complex thought experiment designed to violate the Uncertainty Principle and prove that exact simultaneous measurements were theoretically possible. Bohr, often flanked by Pauli and Heisenberg, would spend the day in deep thought, analyze the puzzle, and defeat Einstein’s thought experiment by dinner time using Einstein’s own theories — such as General Relativity.[14]

Bohr successfully defended the consistency of quantum mechanics against all of Einstein’s challenges. As a result, the conference solidified the Copenhagen interpretation as the dominant, mainstream view of quantum physics for decades to come. However, Einstein never accepted it, setting the stage for his later work on quantum entanglement (the EPR paradox[15]).

continued on the next page ⋯

# Appendix A

## Proof of the Jacobi Identity

Applying the Poisson bracket's definition given in Eq.(68) to the three terms appearing in the Jacobi identity of Eq.(74), we find

$$
\begin{aligned}
\{A,\{B,C\}\} &= \sum_{r=1}^{n}\left[\frac{\partial A}{\partial q_r}\frac{\partial}{\partial p_r}\sum_{s=1}^{n}\left(\frac{\partial B}{\partial q_s}\frac{\partial C}{\partial p_s}-\frac{\partial B}{\partial p_s}\frac{\partial C}{\partial q_s}\right)-\frac{\partial A}{\partial p_r}\frac{\partial}{\partial q_r}\sum_{s=1}^{n}\left(\frac{\partial B}{\partial q_s}\frac{\partial C}{\partial p_s}-\frac{\partial B}{\partial p_s}\frac{\partial C}{\partial q_s}\right)\right] \\
&= \sum_{r=1}^{n}\sum_{s=1}^{n}\left[\frac{\partial A}{\partial q_r}\left(\frac{\partial^2 B}{\partial p_r \partial q_s}\frac{\partial C}{\partial p_s}+\frac{\partial B}{\partial q_s}\frac{\partial^2 C}{\partial p_r \partial p_s}-\frac{\partial^2 B}{\partial p_r \partial p_s}\frac{\partial C}{\partial q_s}-\frac{\partial B}{\partial p_s}\frac{\partial^2 C}{\partial p_r \partial q_s}\right)\right. \\
&\qquad \left.-\frac{\partial A}{\partial p_r}\left(\frac{\partial^2 B}{\partial q_r \partial q_s}\frac{\partial C}{\partial p_s}+\frac{\partial B}{\partial q_s}\frac{\partial^2 C}{\partial q_r \partial p_s}-\frac{\partial^2 B}{\partial q_r \partial p_s}\frac{\partial C}{\partial q_s}-\frac{\partial B}{\partial p_s}\frac{\partial^2 C}{\partial q_r \partial q_s}\right)\right] \\
&= \sum_{r=1}^{n}\sum_{s=1}^{n}\left(\cancel{\frac{\partial A}{\partial q_r}\frac{\partial^2 B}{\partial p_r \partial q_s}\frac{\partial C}{\partial p_s}}+\cancel{\frac{\partial A}{\partial q_r}\frac{\partial B}{\partial q_s}\frac{\partial^2 C}{\partial p_r \partial p_s}}-\cancel{\frac{\partial A}{\partial q_r}\frac{\partial^2 B}{\partial p_r \partial p_s}\frac{\partial C}{\partial q_s}}-\cancel{\frac{\partial A}{\partial q_r}\frac{\partial B}{\partial p_s}\frac{\partial^2 C}{\partial p_r \partial q_s}}\right. \\
&\qquad \left.-\cancel{\frac{\partial A}{\partial p_r}\frac{\partial^2 B}{\partial q_r \partial q_s}\frac{\partial C}{\partial p_s}}-\cancel{\frac{\partial A}{\partial p_r}\frac{\partial B}{\partial q_s}\frac{\partial^2 C}{\partial q_r \partial p_s}}+\cancel{\frac{\partial A}{\partial p_r}\frac{\partial^2 B}{\partial q_r \partial p_s}\frac{\partial C}{\partial q_s}}+\cancel{\frac{\partial A}{\partial p_r}\frac{\partial B}{\partial p_s}\frac{\partial^2 C}{\partial q_r \partial q_s}}\right).
\end{aligned}
\tag{A.1}
$$

$$
\begin{aligned}
\{B,\{C,A\}\} &= \sum_{r=1}^{n}\sum_{s=1}^{n}\left(\cancel{\frac{\partial B}{\partial q_r}\frac{\partial^2 C}{\partial p_r \partial q_s}\frac{\partial A}{\partial p_s}}+\cancel{\frac{\partial B}{\partial q_r}\frac{\partial C}{\partial q_s}\frac{\partial^2 A}{\partial p_r \partial p_s}}-\cancel{\frac{\partial B}{\partial q_r}\frac{\partial^2 C}{\partial p_r \partial p_s}\frac{\partial A}{\partial q_s}}-\cancel{\frac{\partial B}{\partial q_r}\frac{\partial C}{\partial p_s}\frac{\partial^2 A}{\partial p_r \partial q_s}}\right. \\
&\qquad \left.-\cancel{\frac{\partial B}{\partial p_r}\frac{\partial^2 C}{\partial q_r \partial q_s}\frac{\partial A}{\partial p_s}}-\cancel{\frac{\partial B}{\partial p_r}\frac{\partial C}{\partial q_s}\frac{\partial^2 A}{\partial q_r \partial p_s}}+\cancel{\frac{\partial B}{\partial p_r}\frac{\partial^2 C}{\partial q_r \partial p_s}\frac{\partial A}{\partial q_s}}+\cancel{\frac{\partial B}{\partial p_r}\frac{\partial C}{\partial p_s}\frac{\partial^2 A}{\partial q_r \partial q_s}}\right).
\end{aligned}
\tag{A.2}
$$

$$
\begin{aligned}
\{C,\{A,B\}\} &= \sum_{r=1}^{n}\sum_{s=1}^{n}\left(\cancel{\frac{\partial C}{\partial q_r}\frac{\partial^2 A}{\partial p_r \partial q_s}\frac{\partial B}{\partial p_s}}+\cancel{\frac{\partial C}{\partial q_r}\frac{\partial A}{\partial q_s}\frac{\partial^2 B}{\partial p_r \partial p_s}}-\cancel{\frac{\partial C}{\partial q_r}\frac{\partial^2 A}{\partial p_r \partial p_s}\frac{\partial B}{\partial q_s}}-\cancel{\frac{\partial C}{\partial q_r}\frac{\partial A}{\partial p_s}\frac{\partial^2 B}{\partial p_r \partial q_s}}\right. \\
&\qquad \left.-\cancel{\frac{\partial C}{\partial p_r}\frac{\partial^2 A}{\partial q_r \partial q_s}\frac{\partial B}{\partial p_s}}-\cancel{\frac{\partial C}{\partial p_r}\frac{\partial A}{\partial q_s}\frac{\partial^2 B}{\partial q_r \partial p_s}}+\cancel{\frac{\partial C}{\partial p_r}\frac{\partial^2 A}{\partial q_r \partial p_s}\frac{\partial B}{\partial q_s}}+\cancel{\frac{\partial C}{\partial p_r}\frac{\partial A}{\partial p_s}\frac{\partial^2 B}{\partial q_r \partial q_s}}\right).
\end{aligned}
\tag{A.3}
$$

Upon summing the right-hand sides of Eqs.(A.1), (A.2), and (A.3), all twenty-four terms cancel in pairs, thereby confirming the general validity of the Jacobi identity. This pairwise cancellation becomes apparent upon interchanging the dummy summation indices $r$ and $s$ within the symmetric counterparts of the terms, which is permissible since the summation covers all pairs across the identical domain $(1 \le r, s \le n)$.

# Appendix B

## Equivalence of Heisenberg's Matrix Mechanics and Schrödinger's Wave Mechanics

The elements of Heisenberg's position matrix $\tilde{q}$ are the same as the Schrödinger matrix elements of the position operator $\hat{q}$ in the energy eigenbasis $|\psi_n(t)\rangle$; that is,

$$
\begin{aligned}
q_{m,n}e^{\mathrm{i}\omega_{m,n}t} = \langle\psi_m|\hat{q}|\psi_n\rangle &= \int_{-\infty}^{\infty}\psi_m^*(q)e^{\mathrm{i}E_m t/\hbar}q\psi_n(q)e^{-\mathrm{i}E_n t/\hbar}\mathrm{d}q \\
&= e^{\mathrm{i}(E_m-E_n)t/\hbar}\int_{-\infty}^{\infty}\psi_m^*(q)q\psi_n(q)\mathrm{d}q.
\end{aligned}
\tag{B.1}
$$

Similarly, the elements of Heisenberg's momentum matrix $\tilde{p} = \mathcal{m}\dot{\tilde{q}}$ are the same as those of Schrödinger's momentum operator $\hat{p} = -\mathrm{i}\hbar\partial/\partial q$; that is,

$$
\langle\psi_m|\hat{p}|\psi_n\rangle = p_{m,n}e^{\mathrm{i}\omega_{m,n}t} = \mathrm{i}\mathcal{m}\omega_{m,n}q_{m,n}e^{\mathrm{i}\omega_{m,n}t}. \tag{B.2}
$$

To prove the equivalence in the latter case, note that the Hamiltonian of a harmonic or anharmonic oscillator is given by

$$
\widehat{H} = (\hat{p}^2/2\mathcal{m}) + \phi(\hat{q}). \tag{B.3}
$$

Upon invoking the canonical commutation relation $[\hat{q}, \hat{p}] = \mathrm{i}\hbar$, one can readily show that

$$\hat{p} = (m/\mathrm{i}\hbar)[\hat{q}, \hat{H}]. \quad \leftarrow \boxed{\text{recall that } [\hat{q}, \phi(\hat{q})] = 0} \tag{B.4}$$

Consequently,

$$\begin{aligned} \langle\psi_m|\hat{p}|\psi_n\rangle &= (m/\mathrm{i}\hbar)\langle\psi_m|(\hat{q}\hat{H} - \hat{H}\hat{q})|\psi_n\rangle = (m/\mathrm{i}\hbar)(E_n - E_m)\langle\psi_m|\hat{q}|\psi_n\rangle \\ &= (m/\mathrm{i}\hbar)(\hbar\omega_n - \hbar\omega_m)q_{m,n}e^{\mathrm{i}\omega_{m,n}t} = \mathrm{i}m\omega_{m,n}q_{m,n}e^{\mathrm{i}\omega_{m,n}t}. \end{aligned} \tag{B.5}$$

Every other aspect of the Heisenberg formalism, such as the solution to the harmonic oscillator in Sec. 8, can similarly be shown to be in complete alignment with Schrödinger’s wave mechanics.

## Appendix C

## Heisenberg’s Uncertainty Principle

To arrive at the position–momentum uncertainty relation, Heisenberg imagined using a $\gamma$-ray microscope to pinpoint the location of an electron in one-dimensional space $q$. The microscope’s objective lens focuses the incident $\gamma$ rays to a diffraction-limited spot size on the order of one wavelength, namely, $\delta q \cong \lambda \cong 2\pi c/\omega$. However, the momentum kick imparted to the electron (along the $q$-axis) by the impact of a single photon is on the order of $\delta p \cong \hbar\omega/c$. Consequently, $\delta q\delta p$ must be greater than (or at best equal to) a number on the order of the reduced Planck constant $\hbar$.

---

**Digression**: Heisenberg’s original 1927 argument, as sketched above, was subsequently criticized and refined by Bohr, who pointed out that the resolving power of the microscope must be computed via the classical Abbe diffraction formula $\delta q \sim \lambda/\sin\theta$, and that the corresponding momentum uncertainty $\delta p \sim h\sin\theta/\lambda$ arises not simply from an unpredictable kick, but from the unavoidable angular spread required to localize the scattered photon optically. The aperture angle $\theta$ cancels in the product, preserving $\delta q\,\delta p \sim \hbar$.

---

For the time–energy uncertainty product, Heisenberg invoked the inverse relationship between the width $\delta t$ of a light pulse and the corresponding width $\delta\omega \cong 1/\delta t$ of the pulse’s Fourier transform. Considering that a photon’s energy is given by $E = \hbar\omega$, Heisenberg arrived at $\delta E\delta t \gtrsim \hbar$.

For an alternative justification of Heisenberg’s lower bound on the $\delta E\delta t$ product, consider a particle of mass $m$ in linear motion with momentum $p = mv$ along the $q$-axis. The uncertainty in the particle’s kinetic energy $E = p^2/(2m)$ is $\delta E \cong p\delta p/m$, while the corresponding uncertainty in its position is $\delta q = v\delta t$, which yields the uncertainty in the instant of time $t$ at which the particle’s momentum (and, consequently, its energy) is monitored as $\delta t = \delta q/v = m\delta q/p$. The uncertainty product thus emerges as $\delta E\delta t \cong \delta q\delta p \gtrsim \hbar$. This illustrative exercise — as opposed to an independent derivation — confirms that, for a freely moving particle, the position–momentum uncertainty relation $\delta q\delta p \gtrsim \hbar$ can be recast, via the classical kinematic substitution $\delta t = \delta q/v$, into the form $\delta E\delta t \gtrsim \hbar$. This substitution shows the mutual consistency of the two relations for a free particle, but it should not be mistaken for a first-principles derivation of the time–energy relation, since it presupposes (rather than establishes) the link between $t$ and $E$.

---

**Digression**: The time–energy uncertainty relation stands on a different logical ground than the position–momentum relation. Whereas $\delta q\delta p \gtrsim \hbar$ can be derived rigorously from the canonical commutation relation $[\hat{q}, \hat{p}] = \mathrm{i}\hbar$, no analogous self-adjoint time operator conjugate to the Hamiltonian generally exists in quantum mechanics. Heisenberg’s $\delta E\delta t \gtrsim \hbar$ relation therefore remains a heuristic, context-dependent statement rather than a rigorous theorem of the formalism, a point Heisenberg himself did *not* fully address in 1927.

---

Using these and similar arguments, Heisenberg convinced himself and his mentor, Niels Bohr, that material point particles (e.g., electrons, photons) did *not* possess a physical reality (and knowable trajectories) unless and until a measurement established the location, or momentum, or energy of the particle within the unbreakable bounds established by the laws of quantum mechanics. Bohr eventually persuaded Heisenberg — despite the latter’s initial resistance — that the “point particle” concept, taken alone, is incomplete and misleading, and that it must be replaced by the intrinsic wave–particle duality of material objects. Bohr and Heisenberg together asserted that wave and particle perspectives are mutually exclusive yet necessary descriptions of a singular quantum reality. The Bohr–Heisenberg discussions eventually led to the widespread acceptance of Bohr’s beloved complementarity doctrine at the heart of the Copenhagen interpretation.

Decades later, Richard Feynman rejected the ambiguous philosophical framing of complementarity in favor of the physical reality of particles moving across space. Through his path-integral formulation, Feynman reframed quantum behavior so that particles, not waves, remain the fundamental ontological entities while explaining wave-like interference as the result of summing complex-valued probability amplitudes over all possible paths—including many highly nonclassical ones. Feynman stressed the reality of point particles along with the existence of probability amplitudes that allow for the wave–particle duality observed in commonplace physics laboratory experiments. He demonstrated that the apparent duality is simply the natural consequence of summing probability amplitudes across all possible trajectories. In Feynman’s view, Nature does *not* toggle between waves and particles; rather, particles move in accordance with the strict algebraic rules of quantum interference. It should be emphasized that Feynman’s departure from Bohr was interpretive rather than empirical: his path-integral formulation is mathematically equivalent to the Schrödinger equation and reproduces identical experimental predictions; what Feynman rejected was the philosophical necessity of invoking mutually exclusive wave and particle pictures.